\documentclass[sigconf,nonacm]{acmart}

\setcopyright{none}
\renewcommand\footnotetextcopyrightpermission[1]{}
\usepackage{amsmath,amsthm}
\usepackage{algorithm}
\usepackage{algpseudocode}
\usepackage{acmart-taps}
\usepackage{graphicx}
\usepackage{xcolor}
\usepackage{tikz}
\usetikzlibrary{arrows,arrows.meta,decorations.pathreplacing,shapes.geometric}
\usepackage{booktabs}
\AtBeginDocument{%
    \hypersetup{
        colorlinks=true,
        citecolor=blue,
        linkcolor=blue,
        urlcolor=blue,
        pdfstartview=Fit,
        breaklinks=true
    }%
}

\newcommand{\posit}[2]{\mbox{Posit(#1,\,#2)}}
\newcommand{\arctanh}{\operatorname{arctanh}}

\def\BibTeX{{\rm B\kern-.05em{\sc i\kern-.025em b}\kern-.08em
    T\kern-.1667em\lower.7ex\hbox{E}\kern-.125emX}}

\DeclareMathOperator{\sigmoid}{sigmoid}
\DeclareMathOperator{\softmax}{softmax}

\begin{document}

\title{\underline{PDG}-CORDIC: A \underline{P}osit-\underline{D}ecode-\underline{G}uided Low-Latency CORDIC \\for Activation Function}

\author{Yibo Rui}
\authornote{First author.}
\correspondingauthor
\email{230268742@seu.edu.cn}
\affiliation{%
  \institution{Southeast University}
  \department{School of Integrated Circuits}
  \city{Nanjing}
  \country{China}
}

\author{Jiajun Zhang}
\correspondingauthor
\email{zhangjiajun@seu.edu.cn}
\affiliation{%
  \institution{Southeast University}
  \department{School of Integrated Circuits}
  \city{Nanjing}
  \country{China}
}

\begin{abstract}
In edge-AI accelerators, nonlinear activation functions such as \(\tanh\),
\(\sigmoid\), and \(\softmax\) are key latency and cost contributors in
post-accumulation datapaths. CORDIC-based designs provide an efficient hardware
approach to these activation functions, and recent work has replaced IEEE 754
with Posit format to improve accuracy at low bit widths. However, existing
Posit-CORDIC designs still rely on fixed iteration schedules. Posit decoding is
used mainly for format conversion, while the decoded regime, exponent, and
fraction fields remain underutilized for computation control. This paper
designs PDG-CORDIC, a low-latency Posit-decode-guided CORDIC algorithm that
uses decoded Posit fields to guide hyperbolic and linear CORDIC iterations. The
proposed method supports input-scale-aware scheduling, bypass selection, and
adaptive termination while maintaining bounded numerical error. Based on
PDG-CORDIC, we develop a parallel \(\tanh\) architecture and extend it to
\(\sigmoid\) and \(\softmax\) units. PDG-CORDIC reduces the
critical path delay by \(41.7\%\)--\(45.2\%\) for 12-bit \(\tanh\),
\(37.8\%\)--\(42.1\%\) for \(\sigmoid\), and
\(20.2\%\)--\(30.9\%\) for \(\softmax\),within a 28-nm TSMC physical-synthesis evaluation.
\end{abstract}


\maketitle

\section{Introduction}
\label{sec:intro}

Nonlinear functions such as $\tanh$ , $\sigmoid$ and attention $\softmax$, are key non-GEMM operations in Transformer ,Mamba ~\cite{mamba} and edge-AI, affecting throughput, latency, energy efficiency, and hardware resource utilization~\cite{dao2024flashattention2,aspdacpositmac,nongemm}. CORDIC algorithm provides a multiplier-free shift-and-add datapath for efficient implementation of these functions~\cite{meher2009,sycore2025,csimd2025,baharav2024adaptive}.

For IEEE 754 floating-point and fixed-point CORDIC, fixed fields reduce decoding to simple parallel extraction~\cite{iscascordic}.Prior studies therefore focus on kernel-level optimizations under conventional formats, including mixed-radix design, angle-set optimization, and datapath refinement~\cite{mixedradix,zhu2017tcordic,mohamed2023unified,cordicllm} to reduce iteration. For example, Shen et al.~\cite{Efficient} reduce the iteration of CORDIC-based activation functions using a greedy iterative algorithm. However, these works remain tied to conventional operands and overlook the format-dependent optimization opportunities enabled by the emerging Posit format. Posit offers a favorable dynamic-range--accuracy trade-off for AI inference, making it a promising alternative to conventional floating-point formats and opening a new perspective for CORDIC optimization~\cite{9583876,quire2,9737228}.Lim et al.~\cite{positcordic_cf} exploit Posit exponent information for exponent-guided starting-index selection in circular CORDIC. However, their method is software-oriented and does not support hyperbolic activation functions with restricted convergence. Anwar Muhammed et al.~\cite{positcordiclut} reduce circular CORDIC iterations with a SoftPosit~\cite{softposit}-based LUT angle-selection scheme, which selects the elementary angle closest to the current residual. Although it achieves about 76\% fewer iterations for \(\sin\) and \(\cos\) than classical CORDIC, the method does not target hyperbolic activation functions, and its exhaustive LUT search would increase hardware storage and control complexity. POCO~\cite{poco} targets hardware implementations of \(\tanh\), \(\sigmoid\), and \(\softmax\), achieving better PPA than IEEE 754 baselines. However, its long fixed iteration range does not exploit input-dependent scheduling, leaving the iterative latency of CORDIC hardware largely unaddressed.

At the architectural level, recent Posit units and processors, such as FPPU~\cite{fppu}, POCO~\cite{poco}, POSEIDON~\cite{POSEIDON}, and PERCIVAL~\cite{percival}, demonstrate pipelined Posit computation. They typically adopt an isolated decode--compute--encode flow, decoding operands into an intermediate representation before arithmetic execution and encoding the results back to Posit~\cite{yu2024minotaur}. Compared with fixed-field IEEE 754, Posit's run-length regime field increases decoding latency and hardware overhead~\cite{dualposit}. Yet existing designs still isolate decoding from the arithmetic datapath, leaving the decoded information unused for improving throughout. Based on the above analysis, we propose the PDG-CORDIC(Posit-Decode-Guided CORDIC, hereinafter referred to as PDG), summarized as follows:

\begin{table}[!t]
\centering
\caption{Regime bit patterns and corresponding $k$ values}
\label{tab:regime_k}
\renewcommand{\arraystretch}{1.1}
\resizebox{\linewidth}{!}{%
\begin{tabular}{@{}ccccccccc@{}}
\toprule
Binary & 0000 & 0001 & 001x & 01xx & 10xx & 110x & 1110 & 1111 \\
\midrule
$k$    & $-4$ & $-3$ & $-2$ & $-1$ &  $0$ &  $1$ &  $2$ &  $3$ \\
\bottomrule
\end{tabular}}
\vspace{-15pt}
\end{table}

\begin{itemize}
    \item We propose PDG-CORDIC, a low-latency Posit decode-guided CORDIC
     for activation-function hardware. The method exploits decoded
    regime, exponent, and fraction fields to guide hyperbolic and linear CORDIC
    scheduling, reducing redundant rotations according to the input scale.

    \item Based on PDG-CORDIC, we develop a pipelined \(\tanh\) architecture
    that integrates Posit decoding, bypass selection, and adaptive
    iteration scheduling into the datapath.

    \item We further extend the \(\tanh\) architecture to\(\sigmoid\) and \(\softmax\), forming a unified Posit activation-function architecture. The
    design is implemented and evaluated for Posit(10,1), Posit(12,1),
    Posit(12,2), and Posit(12,3) under a 28-nm TSMC.
\end{itemize}


\section{Preliminaries}
\label{sec:background_chapter}

\subsection{Posit Format}
\label{sec:background}

A \posit{N}{es} number contains four fields: sign, regime, exponent, and fraction, as shown in Fig.~\ref{fig:posit_format}~\cite{posit}.Unlike fixed-field IEEE 754 , where the sign, exponent, and fraction widths are fixed, Posit introduces a run-length regime field, where a run of identical bits is terminated by the first opposite bit. Thus, exponent and fraction boundaries depend on the decoded regime length. A run of \(m\) 1s gives \(k=m-1\), whereas a run of \(m\) 0s gives \(k=-m\), as summarized in Table~\ref{tab:regime_k}. After regime parsing, the remaining \(L_r=N-1-L_{reg}\) bits are assigned to the exponent and fraction fields:
\begin{equation}
L_{exp}=\max(0,\min(es,L_r)), \qquad
L_{frac}=\max(0,L_r-L_{exp}).
\label{L}
\end{equation}
 Decoding produces the sign \(s\), regime value \(k\), exponent value \(e\), and fraction value \(f\). Prior work~\cite{positaccess,PDPU,positdnn} shows that typical neural-network data ranges rarely trigger regime-induced squeezing of the exponent and fraction fields; these corner cases are therefore not considered. The regime and exponent fields define the scale exponent
\(E_x=k\cdot 2^{es}+e\), while \(f\in[1,2)\); therefore, \(|x|\in[2^{E_x},\,2^{E_x+1})\). The decoded value is:
\begin{equation}
x = (-1)^s \cdot 2^{k\cdot 2^{es}} \cdot 2^e \cdot f
  = (-1)^s \cdot 2^{E_x} \cdot f.
\label{eq:posit_decode}
\vspace{-5pt}
\end{equation}

Prior work~\cite{isscc} reduces regime-decoding energy through optimized decoder, but leaves the decoded information unused for downstream arithmetic. PDG we proposed exploits this information during decoding to guide subsequent computation.


\begin{figure}[!t]
\centering
\includegraphics[width=\linewidth]{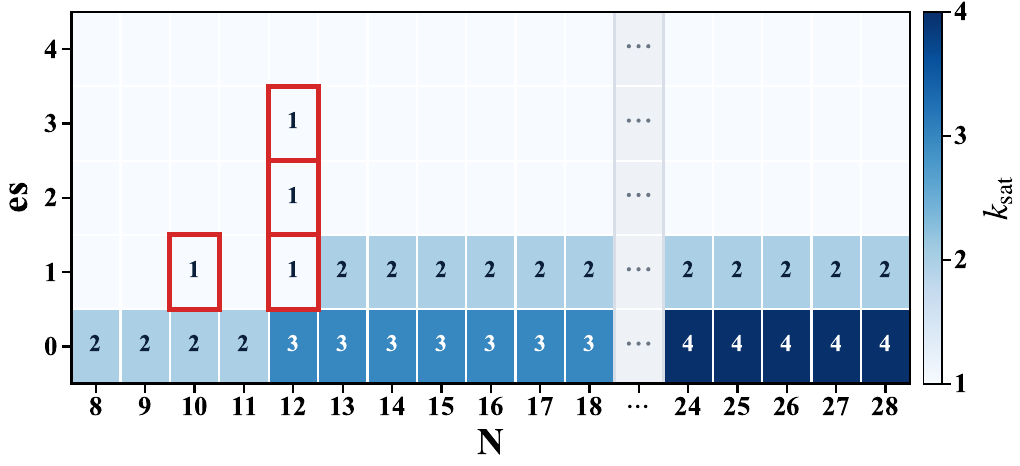}
\caption{\(k_{\mathrm{sat}}\) distribution across tested \((N,es)\) Posit formats.}
\label{fig:ksat_discrete_heatmap}
\vspace{-15pt}
\end{figure}

\begin{figure}[!t]
\centering
\begin{tikzpicture}[baseline,x=1cm,y=1cm]
\draw[decorate,decoration={brace,amplitude=3pt,raise=1pt}]
    (0,0.2)--(0.65,0.2);
\node at (0.325,0.55) {\small Sign};
\draw[decorate,decoration={brace,amplitude=3pt,raise=1pt}]
    (0.78,0.2)--(1.83,0.2);
\node at (1.305,0.55) {\small Regime};
\draw[decorate,decoration={brace,amplitude=3pt,raise=1pt}]
    (1.96,0.2)--(3.71,0.2);
\node at (2.835,0.55) {\small Exponent};
\draw[decorate,decoration={brace,amplitude=3pt,raise=1pt}]
    (3.84,0.2)--(5.59,0.2);
\node at (4.715,0.55) {\small Fraction};
\node at (0.325,0)  {$s$};
\node at (1.305,0)  {$rr\!\ldots\!\bar{r}$};
\node at (2.835,0)  {$e_1 e_2\!\ldots\!e_{es}$};
\node at (4.715,0)  {$f_1 f_2\!\ldots\!f_m$};
\draw[decorate,decoration={brace,mirror,amplitude=3pt,raise=1pt}]
    (0,-0.2)--(5.59,-0.2)
    node[midway,below=3pt]{$N$ bits};
\end{tikzpicture}
\caption{Structure of a Posit \((N, es)\) number.}
\label{fig:posit_format}
\vspace{-20pt}
\end{figure}

\subsection{CORDIC \& Activation Function}
\label{sec:CORDICalgorithm}

CORDIC computes elementary functions through a sequence of shift-and-add
iterations, where each iteration updates the residual and refines the
output without using multipliers~\cite{meher2009}. It supports circular,
hyperbolic, and linear modes. For hyperbolic activation functions, negative
iterations are included to improve convergence and accuracy~\cite{concept,chen,luo}. Since this work targets \(\tanh\), \(\sigmoid\), and \(\softmax\), we focus on the
hyperbolic mode and the linear mode. The hyperbolic mode computes \(\sinh(x)\) and \(\cosh(x)\) as follows:
\begin{equation}
\left\{
\begin{aligned}
x_{i+1} &= x_i + d_i 2^{-i} y_i, \\
y_{i+1} &= y_i + d_i 2^{-i} x_i, \\
z_{i+1} &= z_i - d_i \arctanh(2^{-i}),
d_i=\mathrm{sgn}(z_i).\
\end{aligned}
\right.
\label{eq:hyp_iter}
\end{equation}
With the initial state \((x_0,y_0,z_0)=(1,0,x)\), hyperbolic mode gives
\(\cosh(x)=Kx_n\) and \(\sinh(x)=Ky_n\), where \(K\) is the scaling factor. For a fixed and sufficiently long iteration schedule
\(\mathcal{I}\), it is computed as
\(K=\prod_{i\in\mathcal{I}}1/\sqrt{1-2^{-2i}}\ \approx1.2075\).Its convergence domain is restricted by the positive-index coverage
\(\Theta_{+}=\sum_{i=1}^{\infty}\arctanh(2^{-i})\approx 1.05547\).
Hyperbolic mode introduces negative-index pre-rotations, replacing \(\arctanh(2^{-i})\) in Eq.~\eqref{eq:hyp_iter} with \(\arctanh(1-2^{i-2})\).
POCO~\cite{poco} uses a fixed schedule starting from \(i=-5\) with selected repeated indices, ensuring convergence but introducing redundant iterations for all inputs. The linear mode computes division as follows:
\begin{equation}
\left\{
\begin{aligned}
x_{i+1} &= x_i, \\
y_{i+1} &= y_i - d_i 2^{-i} x_i, \\
z_{i+1} &= z_i + d_i 2^{-i},d_i=-\mathrm{sgn}(y_i).
\end{aligned}
\right.
\label{eq:lin_iter}
\end{equation}
With the initial state \((x_0,y_0,z_0)=(x,y,0)\), the iterations drive \(y_i\) toward zero and accumulate the quotient in \(z_i\), yielding \(z_n = y/x\). Unlike the hyperbolic mode, it does not require \(K\).

These two modes form the basis of PDG and support the activation functions in Table~\ref{eq:act_reductions}. Since \(\sigmoid\) and \(\softmax\) can be constructed from \(\tanh\), we use \(\tanh\) to illustrate the computation flow.

\begin{figure}[!t]
\centering
\includegraphics[width=\linewidth]{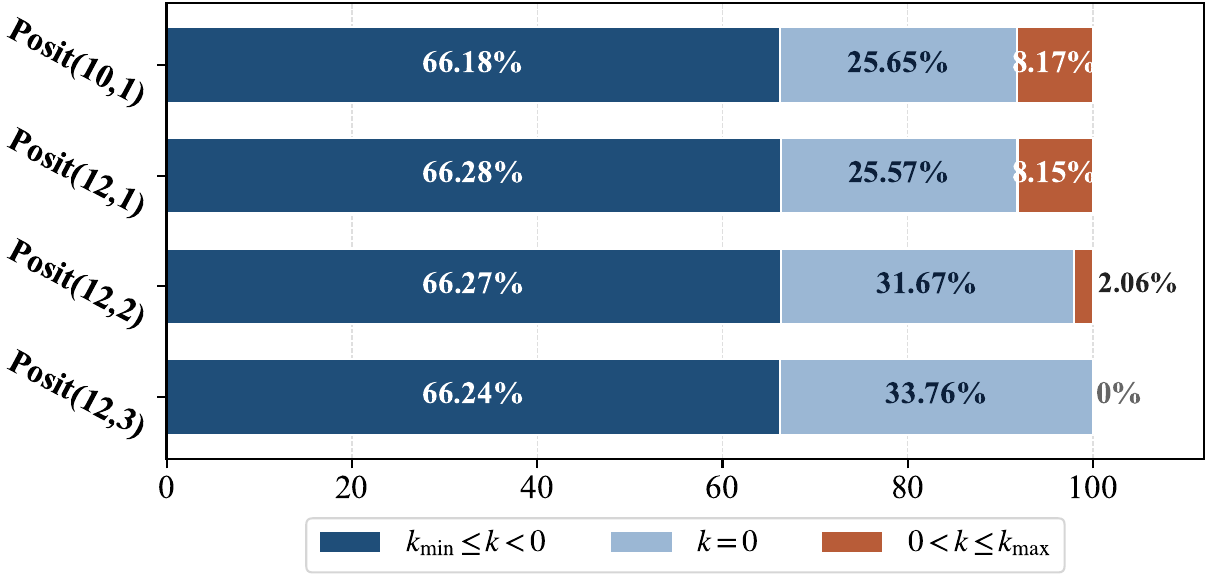}
\caption{Input distribution across the three \(k\)-regime classes for the target Posit formats.}
\label{fig:stageb_partition_proportional_axis}
\vspace{-15pt}
\end{figure}

\section{Methodology of  PDG-CORDIC}
\label{sec:pdg}

PDG uses the Posit decoding information introduced in Section~\ref{sec:background} for CORDIC index scheduling. It exploits scale cues revealed during decoding to approximate the target rotation index, reducing iteration cycles and redundant direction-reversal iterations without changing the standard radix-2 CORDIC update. The architecture consists of two modules: HCU(Hyperbolic CORDIC Unit), organized into Stages~A--D, and LCU(Linear CORDIC Unit), organized as Stage~E.

\begin{algorithm}[!t]
\caption{Stage-B Regime-Guided Scheduling}
\label{alg:stageb}
\begin{algorithmic}[1]
\Require $(x_A,y_A,Z_A)$, $d_A=+1$, decoded $k$
\Ensure $(x_B,y_B,Z_B,d_B)$ or saturation bypass output
\If{$k_{\rm sat}\le k\le k_{\max}$}
    \State \Return saturation bypass output
\ElsIf{$k=0$}
    \State $i_B\gets 0,\alpha_B\gets\arctanh(0.75)$
    \State $Z_B\gets Z_A-d_A\alpha_B
        =(2^e f-1)+(1-\arctanh(0.75))$\label{line:stageb_residual}
    \State $(x_B,y_B)\gets
    (x_A+d_A\cdot0.75\,y_A,\;y_A+d_A\cdot0.75\,x_A)$
\ElsIf{$k_{\min}\le k<0$}
    \State $i_B\gets -k \cdot 2^{es},\alpha_B\gets\arctanh(2^{-i_B})\approx 2^{-i_B}$
    \State $Z_B\gets Z_A-d_A \alpha_B
        \approx 2^{k \cdot 2^{es}}(2^e \cdot f-1)$\label{line:stageb_residual1}
    \State $(x_B,y_B)\gets
    (x_A+d_A \cdot 2^{-i_B} \cdot y_A,\;y_A+d_A \cdot 2^{-i_B} \cdot x_A)$
\EndIf
\State $d_B\gets +1$
\State \Return $(x_B,y_B,Z_B,d_B)$
\end{algorithmic}
\end{algorithm}

\aptLtoX{\begin{subequations}\label{eq:act_reductions}
\begin{align}
\tanh(x) &= \frac{\sinh(x)}{\cosh(x)}, \label{eq:tanh}\\
\operatorname{sigmoid}(x) &= \frac{1+\tanh(x/2)}{2}, \label{eq:sigmoid}\\
\operatorname{softmax}(x_i) &=  \frac{e^{x_i}}{\sum_j e^{x_j}}, \qquad e^x = \frac{1+\tanh\!\left(\frac{x}{2}\right)}
          {1-\tanh\!\left(\frac{x}{2}\right)}. \label{eq:exp_tanh}
\end{align}
\end{subequations}}{\begin{table}[t]
\centering
\begin{minipage}{0.98\linewidth}
\begin{subequations}\label{eq:act_reductions}
\begin{align}
\tanh(x)              &= \frac{\sinh(x)}{\cosh(x)}, \label{eq:tanh}\\
\mathrm{sigmoid}(x)   &= \frac{1+\tanh(x/2)}{2}, \label{eq:sigmoid}\\
\mathrm{softmax}(x_i) &= \frac{e^{x_i}}{\sum_j e^{x_j}}, \qquad
e^x = \frac{1+\tanh\!\left(\frac{x}{2}\right)}
           {1-\tanh\!\left(\frac{x}{2}\right)}.
\label{eq:exp_tanh}
\end{align}
\end{subequations}
\end{minipage}
\end{table}}

\subsection{Stage~A \& Stage~B of HCU}
\label{sec:stageb}

Stage~A extracts the sign bit \(s\) for final sign restoration, bypasses Posit special cases \(x\in\{0,\mathrm{NaR}\}\)~\cite{posit}, and converts other negative inputs to \(|x|\) by two's-complement negation.


As shown in Table~\ref{tab:regime_k} and Algorithms~\ref{alg:stageb}, Stage~B derives \(k\) using leading-zero/one detection, giving the input-magnitude bound \(x\in[2^{k\cdot 2^{es}},\,2^{k\cdot 2^{es}+1})\). This bound determines the CORDIC starting index for each \(k\) case discussed below.

\subsubsection{$k_{max} \ge k \ge k_{sat}$}
\label{baohe}
Within Posit range defined in Section~\ref{sec:background}, the exponent field is fully available, so \(L_{\mathrm{exp}}=es\) and \(L_{\mathrm{frac}}=L_r-L_{\mathrm{exp}}\). This decoded fraction length defines an input-adaptive precision target, and PDG sets the stopping threshold to \(\varepsilon=2^{-(L_{\mathrm{frac}}+g)}\) according to Eq.~\eqref{L}. Here, \(g\) denotes the guard-bit count for intermediate values and the subsequent LCU division; this work uses \(g=2\) for both HCU and LCU. The saturation-bypass residual is:
\begin{equation}
\Delta_{\tanh}(x)=1-\tanh(x)
=\frac{2}{e^{2x}+1}\approx 2e^{-2x}.
\label{eq:stageb_delta_tanh}
\end{equation}

For conservative saturation, we use the smallest threshold:
\begin{equation}
\varepsilon_{\min}=2^{-(L_{\mathrm{frac},\max}+g)}, \quad
L_{\mathrm{frac},\max}=N-1-2-es .
\label{eq:stageb_delta_sat}
\end{equation}

Combining Eqs.~\eqref{eq:stageb_delta_tanh} and
\eqref{eq:stageb_delta_sat}, we obtain the approximated saturation point
\(x_{\mathrm{sat}}\) in Eq.~\eqref{eq:stageb_xsat} and the regime threshold
\(k_{\mathrm{sat}}\) in Eq.~\eqref{eq:ksat}. For the target posit format, Fig.~\ref{fig:ksat_discrete_heatmap} shows \(k_{\mathrm{sat}}=1\), so inputs with \(k>0\) all enter the saturation-bypass path. The Stage-B partition in Fig.~\ref{fig:stageb_partition_proportional_axis}, measured on BERT~\cite{bert} and ALBERT~\cite{albert} \(\tanh\) inputs, shows that only a small percentage of quantized samples falls into this bypass region, supporting the feasibility of the approximation.
\begin{equation}
\begin{aligned}
x_{\mathrm{sat}}
&\approx \frac{(L_{\mathrm{frac},\max}+g+1)\ln 2}{2} \\
&= \frac{(N-1-2-es+g+1)\ln 2}{2}
\end{aligned}
\label{eq:stageb_xsat}
\end{equation}

\begin{equation}
k_{\mathrm{sat}}
=
\left\lceil
\frac{\log_2(x_{\mathrm{sat}})}{2^{es}}
\right\rceil
=
\left\lceil
\frac{
\log_2\!\left(\frac{(N-1-2-es+g+1)\ln 2}{2}\right)
}{2^{es}}
\right\rceil 
\label{eq:ksat}
\end{equation}

\subsubsection{\(k=0\)}
\label{kdengyu0}
This branch avoids saturation but may still exceed the hyperbolic CORDIC
convergence domain in Section~\ref{sec:CORDICalgorithm}. Since \(k=0\)
offers no further scale discrimination, Stage~B applies only a unified
\(i_B=0\) rotation with
\(\alpha_B=\arctanh(0.75)\) to reduce \(Z_B\), avoiding
POCO's input-independent negative-index preprocessing~\cite{poco}. The residual is computed as in Algorithm~\ref{alg:stageb}, line~\ref{line:stageb_residual}:
\begin{equation}
Z_B
= \left(2^e \cdot f - 1\right)
  + \left(1-\arctanh(0.75)\right).
\label{eq:stageb_k0_residual}
\end{equation}

\subsubsection{\(k_{\min}\le k<0\)}
For negative \(k\), Stage~B selects \(i_B=-k\cdot2^{es}\ge0\) by aligning
the first iteration with the decoded lower bound. When \(i_B\ge3\),
\(\alpha_B=\arctanh(2^{-i_B})\approx2^{-i_B}=2^{k\cdot2^{es}}\), so this
alignment approximates the first iteration and leaves
\(Z_B>0\) and \(d_B=+1\). The residual is computed as in Algorithm~\ref{alg:stageb}, line~\ref{line:stageb_residual1}:
\begin{equation}
Z_B
\approx 2^{k\cdot 2^{es}} \left(2^e \cdot f - 1\right).
\label{eq:Z1}
\end{equation}

Thus, the \(k=0\) and negative-\(k\) branches share the same hardware except for the pre-stored constant \(1-\arctanh(0.75)\).


\begin{algorithm}[t]
\caption{Stage-C Exponent/Fraction-Guided Scheduling}
\label{alg:stagec}
\begin{algorithmic}[1]
\Require $(x_B,y_B,Z_B)$,$d_B=+1$,decoded \(k\), exponent \(e\), and fraction field \(F\)
\Ensure $(x_C,y_C,Z_C,d_C)$ or saturation bypass output

\If{$k=0$}
    \If{$1<e<2^{es}$}
        \State \Return saturation bypass output
    \ElsIf{$e=1$}
        \State Read \(F_{\mathrm{sat}}\) from the threshold table
        \If{$F\ge F_{\mathrm{sat}}$}
            \State \Return saturation bypass output
        \Else
            \State \(i_{C_1}\gets -1,\quad i_{C_2}\gets \mathrm{LUT}(F)\)
            \State \Return \((i_{C_1},i_{C_2})\)
        \EndIf
    \ElsIf{$e=0$ and $F>0$}
        \State \(q\gets\mathrm{LZC}(F)\)
        \State \(i_C\gets q-1\) if \(F=1\); otherwise \(i_C\gets q\)
        \State \Return \(i_C\)
    \ElsIf{$e=0$ and $F=0$}
        \State \Return LUT output
    \EndIf

\ElsIf{$k_{\min}\le k<0$}
    \If{$e\ge1$}
        \State \(\sigma\gets 0\) if \(\bigvee_{j=1}^{e}b_j=1\); otherwise \(\sigma\gets1\)
        \State \(i_C\gets -(k \cdot 2^{es}+e-\sigma)\)
    \ElsIf{$e=0$ and $F>0$}
        \State \(p\gets\mathrm{LZC}(F),i_C\gets -k \cdot 2^{es}+p+1\)
    \ElsIf{$e=0$ and $F=0$}
        \State \Return LUT output
    \EndIf
    \State \Return \(i_C\)
\EndIf
\end{algorithmic}
\end{algorithm}

\subsection{ Stage~C \& Stage~D of HCU}
\label{sec:stageC}

Stage~C further processes the non-bypass outputs of Stage~B using the decoded exponent \(e\) and fraction \(F=(b_1b_2\ldots b_{L_{\mathrm{frac}}})_2\), the integer value of the \(L_{\mathrm{frac}}\)-bit fraction field.

\subsubsection{$k=0$}
\begin{figure}[!t]
\centering
\includegraphics[width=\linewidth]{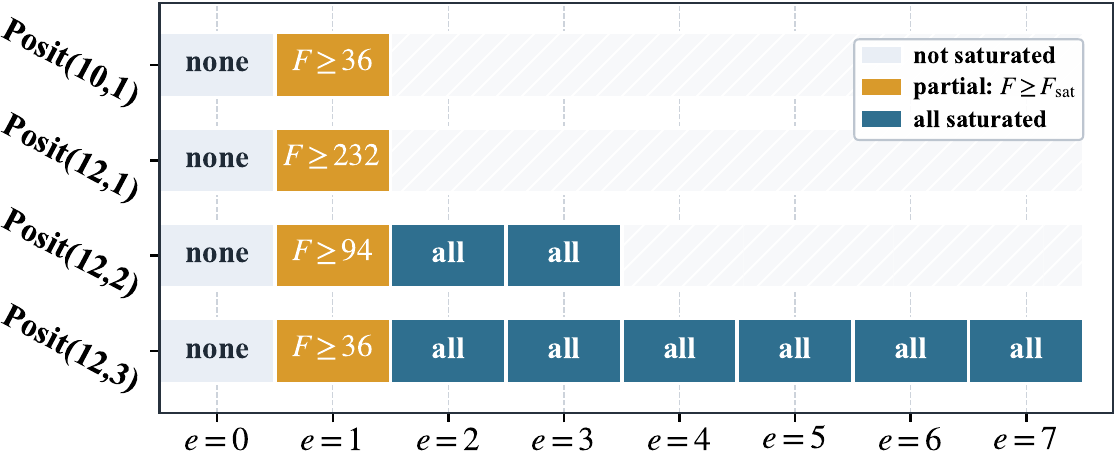}
\caption{\(k=0\) saturation thresholds across target Posit formats.}
\label{fig:k0_focus_formats_saturation}
\vspace{-15pt}
\end{figure}

After the \(i_B=0\) negative-index iteration , some samples may still exceed the convergence domain, so Stage~C further subdivides this branch:

\textbf{\boldmath{\(1<e<2^{es}\):}}
For \(x=2^e(1+F \cdot 2^{-L_{\mathrm{frac}}})\) and \(\varepsilon=2^{-(L_{\mathrm{frac}}+g)}\)in Section~\ref{sec:stageb}, the saturation condition \(\tanh(x)\ge 1-\varepsilon\) yields the raw fraction threshold:
\begin{equation}
F_{\mathrm{sat}}^{\mathrm{raw}} =
\left\lceil
2^{L_{\mathrm{frac}}}
\left[
2^{-e}\operatorname{arctanh}\!\left(1-2^{-(L_{\mathrm{frac}}+g)}\right)-1
\right]
\right\rceil .
\label{eq:stagec_k0_fsat}
\end{equation}
The stored threshold \(F_{\mathrm{sat}}\) is obtained by clipping
\(F_{\mathrm{sat}}^{\mathrm{raw}}\) to
\(0\le F_{\mathrm{sat}}\le 2^{L_{\mathrm{frac}}}\).
As shown in Fig.~\ref{fig:k0_focus_formats_saturation},
\(F_{\mathrm{sat}}=0\) for the target Posit formats, so this branch is fully bypassed.

\textbf{\boldmath{\(e=1\):}}
Fig.~\ref{fig:k0_focus_formats_saturation} shows that, for \(e=1\), only a bounded fraction range remains within the convergence domain. Stage~C uses a pre-stored format-dependent threshold \(F_{\mathrm{sat}}\) (e.g., \(F_{\mathrm{sat}}=50\) for \posit{12}{2}); if \(F\ge F_{\mathrm{sat}}\), the HCU bypasses CORDIC and outputs \(\tanh(x)\approx 1\). For \(0 \le F < F_{\mathrm{sat}}\), the Stage-B residual can still exceed the convergence range. In \posit{12}{2}, for example, \(Z_B \in (1.02704,1.79267)\), which violates Section~\ref{sec:CORDICalgorithm}. Stage~C applies one additional negative-index iteration with \(i_{C_1}=-1\);
since \(\alpha_{C_1}\approx1.35402\), the residual becomes
\(Z_{C_1}\approx F/64-0.32698\in(-0.32698,0.43865)\), satisfying the
convergence requirement. The following iteration index $i_{C_2}$ is selected according to the remaining
residual, i.e.,
$\operatorname{arctanh}(2^{-i_{C_2}})\approx 2^{-i_{C_2}}\approx |Z_{C_1}|$. In hardware, the mapping from $F$ to $i_{C_2}$ is implemented as a small
format-dependent ROM generated offline from this relation.


\textbf{\boldmath{\(e=0,\; F>0\):}}
In this branch, Stage~B residual is mainly determined by the fraction field. Stage~C uses the leading-zero count \(q=\mathrm{LZC}(b_1\ldots b_{L_{\mathrm{frac}}})\) to select the next guided index. Since the first nonzero fraction bit appears at position \(q+1\), \(2^{-(q+1)}\le f-1<2^{-q}\), Stage~C selects \(i_C=q\) for all \(F>1\). For the boundary case \(F=1\), choosing \(i_C=q\) may leave the residual beyond the remaining positive-index coverage, as in \posit{12}{1} with \(L_{\mathrm{frac}}=8\). Stage~C therefore applies a one-entry boundary correction,\(i_C = q-1\) if \(F=1\), and \(i_C=q\) otherwise.
This keeps the residual within the range covered by Stage~D for the target Posit formats.

\textbf{\boldmath{\(e=0,\;F=0\):}}
Stage~C uses the LUT-bypass path for a zero fraction field.

\subsubsection{\(k_{\min}\le k<0\)}
For negative $k$, Stage~C selects \(i_C\) by matching \(\arctanh(2^{-i_C})\) to the residual \(Z_B\) in Eq.~\eqref{eq:Z1}:
\begin{equation}
i_C = -\left(k \cdot 2^{es}+
\left\lfloor\log_2(2^e \cdot f-1)\right\rfloor\right).
\label{eq:i2_gen}
\end{equation}
Since \(2^e \cdot f-1=(2^e-1)+\sum_{j=1}^{L_{\mathrm{frac}}} b_j2^{e-j}\), the decoded exponent and fraction bits determine the  three cases:

\textbf{\boldmath{\(e \ge 1\):}}
Since \(f\in[1,2)\), \(2^e f-1\in[2^e-1,\,2^{e+1}-1)\). Therefore,
\(\lfloor\log_2(2^e f-1)\rfloor\) is determined by whether the leading
\(e\) fraction bits in Eq.~\eqref{eq:lll} contain a nonzero bit. We define
\(\sigma=0\) when \(\bigvee_{j=1}^{e} b_j=1\), and \(\sigma=1\) otherwise;
under this definition, the guided index is given in Eq.~\eqref{eq:i2_c3}.
\begin{equation}
\lfloor\log_2(2^e f-1)\rfloor =
\begin{cases}
e,   & \bigvee_{j=1}^{e} b_j = 1,\\
e-1, & \bigvee_{j=1}^{e} b_j = 0.
\end{cases}
\label{eq:lll}
\end{equation}

\begin{equation}
i_C = -(k \cdot 2^{es}+e-\sigma)
\label{eq:i2_c3}
\end{equation}
Thus, this case requires only an OR reduction over \(b_1,\ldots,b_e\).

\begin{figure*}[!t]
\centering
\includegraphics[width=\textwidth]{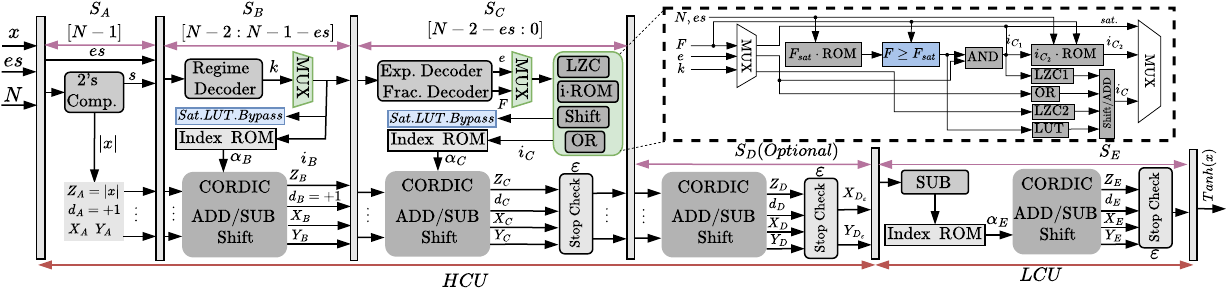}
\caption{Hardware architecture of the PDG-based \(\tanh\) unit.}
\label{fig:framework1}
\end{figure*}


\begin{algorithm}[!t]
\caption{Stage-E Exponent-Guided Linear CORDIC}
\label{alg:lcu}
\begin{algorithmic}[1]
\Require $u_0,v_0,k_u,e_u,k_v,e_v,es,\varepsilon$
\Ensure $z_{\rm out}\approx v_0/u_0$
\State $u\gets u_0,\quad v\gets v_0,\quad z\gets0$
\State $E_u\gets k_u2^{es}+e_u,\quad E_v\gets k_v2^{es}+e_v,\Delta E\gets E_u-E_v$
\State $i_E\gets \Delta E$ if $\Delta E>0$, else $i_E\gets1$
\For{$i=i_E,i_{E+1},\ldots$}
    \If{$|v|\le |u|\varepsilon$}
        \State \textbf{break}
    \EndIf
    \State $d\gets +1$ if $v\ge0$, else $d\gets -1$
    \State $v\gets v-d\cdot 2^{-i}u,z\gets z+d\cdot 2^{-i}$
\EndFor
\State \Return $z_{\rm out}\gets z$
\end{algorithmic}
\end{algorithm}

\begin{figure}[!t]
    \centering

    \includegraphics[width=0.88\linewidth]{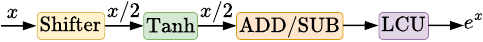}\\[-0.2em]
    \textbf{(a)}

    \vspace{0.1em}

    \includegraphics[width=0.88\linewidth]{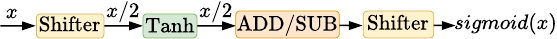}\\[-0.2em]
    \textbf{(b)}

    \vspace{0.1em}

    \includegraphics[width=0.88\linewidth]{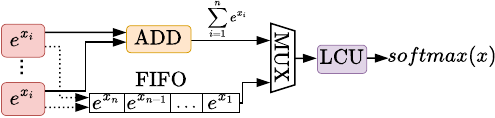}\\[-0.2em]
    \textbf{(c)}

    \caption{Combined implementation of $e^x$, sigmoid, and softmax.}
    \label{fig:act-combined}
    \vspace{-20pt}
\end{figure}


\textbf{\boldmath{\(e=0,\,F>0\):}}
For \(e=0\), \(2^e f-1=(0.b_1b_2\ldots b_{L_{\mathrm{frac}}})_2\). Let \(p=\mathrm{LZC}(F)\). Since the first nonzero fraction bit appears at position \(p+1\), \(\lfloor\log_2(f-1)\rfloor=-(p+1)\), yielding:
\begin{equation}
i_C = -k \cdot 2^{es}+p+1.
\label{eq:i2_c2}
\end{equation}

\textbf{\boldmath{\(e=0,\,F=0\):}}
Here, the decoded fraction is zero and \(Z_B=0\), so no residual rotation is required. Thus, \(\tanh(x)\) is read from a small \(k\)-indexed LUT without further iterations.

After Stage~C, \(Z_C=Z_B-d_C\alpha_C\) is compared with \(\varepsilon=2^{-(L_{\mathrm{frac}}+g)}\). If \(|Z_C|\le\varepsilon\), \((x_i,y_i)\) is forwarded to the LCU; otherwise, \(Z_C\) enters Stage~D for further iterations.


Stage~D performs only the remaining sequential hyperbolic CORDIC tail when needed. It starts from \(i_{\mathrm{D0}}=i_C+1\) to avoid redundant low-index iterations, updates the residual using Eq.~\eqref{eq:hyp_iter}, and stops when \(|z_t|\le\varepsilon=2^{-(L_{\mathrm{frac}}+g)}\).

When the residual satisfies the \(\varepsilon\), the
HCU outputs the uncompensated \((x_n,y_n)\), with
\(x_n=\cosh(x)/K\) and \(y_n=\sinh(x)/K\). Because the two components share
the same scaling factor \(K\), it cancels in the
subsequent LCU division~\cite{Efficient}, so \((x_n,y_n)\) is passed directly to the LCU as
\((u_0,v_0)\).

\subsection{Stage~E of LCU}
\label{sec:lcu}

Algorithm~\ref{alg:lcu} summarizes Stage~E. Starting from \((u_0,v_0)\), Stage~E performs the division for \(\tanh\). In contrast to~\cite{positcordic_cf}, which applies exponent-based initial-index selection to circular CORDIC, Stage~E extends this idea to linear division to reduce redundant iterations. Lines~1--4 initialize \(u\), \(v\), and \(z\), compute
\(\Delta E=E_u-E_v\), where \(E_u=k_u2^{es}+e_u\) and
\(E_v=k_v2^{es}+e_v\), and set the starting iteration index as
\(i_E=\Delta E\) for \(\Delta E>0\) or \(i_E=1\) for \(\Delta E=0\).
The latter case follows from \(v_0/u_0\in[0.5,1)\). Because the
\(\tanh\) path satisfies \(0\le v_0<u_0\), only \(\Delta E\ge0\) is
considered. Lines~5--10 perform division iterations from \(i_E\)
until \(|v_i|\le |u_i|\varepsilon\), where
\(\varepsilon=2^{-(L_{\mathrm{frac}}+g)}\).

\section{Hardware Implementation}
\label{sec:hardware}
\subsection{Intermediate Register }
\label{sec:quire}

A Quire is a wide fixed-point accumulator that preserves exact or high-precision intermediate results before final rounding~\cite{quire1,quire2,quire3}. Prior work~\cite{positcordic_cf} adopts a Quire-like residual register for accurate CORDIC direction selection. In PDG, \(d_i\) fixes most to \(+1\), and \(K\) cancels in the final division. Thus, a Quire-like residual path is unnecessary. Accordingly, \(x_i\), \(y_i\), and \(z_i\) are stored as decoded intermediates~\cite{yu2024minotaur} using a POCO-like register format~\cite{poco} in both HCU and LCU.\enlargethispage{10pt}

\subsection{Parallel Datapath of the PDG-Based Tanh} 
\label{sec:tanh_pipeline}

Fig.~\ref{fig:framework1} illustrates the implementation of the proposed \(\tanh\) unit in Section~\ref{sec:pdg}. The upper part performs Posit decoding, whereas the lower part executes the CORDIC. By deriving scheduling, bypass, and early-stop signals from the decoded information, the pipeline couples decoding with CORDIC control while preserving the multiplier-free shift-and-add structure.

The HCU contains four pipeline stages. \(S_A\) forwards the absolute input
value, and \(S_B\) decodes the regime field using LZC/LOZ logic. The most
involved stage, \(S_C\), maps the decoded exponent and fraction fields to
branch-selection and CORDIC-control signals. As shown in the upper-right part
of Fig.~\ref{fig:framework1}, this mapping is implemented with lightweight
MUX, OR, LZC, and two ROM blocks precomputed for the target Posit configuration
\((N, es)\), preserving the multiplier-free shift-and-add nature of CORDIC. An
\(\varepsilon\)-controlled condition then determines whether \(S_D\) is
activated, after which the HCU output pair \((x,y)\) is passed to the LCU as
\((u_0,v_0)\). In the LCU, \(S_E\) computes \(\Delta E=E_u-E_v\), selects the
initial linear-CORDIC index \(i_E\), and performs division until
\(|v_i|\le |u_i|\varepsilon\). The output magnitude is finally combined with
the original sign and encoded into the target Posit formats.


\subsection{Activation Function Extension}
\label{sec:activation_extension}

Fig.~\ref{fig:act-combined} shows the reuse of the proposed \(\tanh\) datapath for \(\exp\), \(\sigmoid\), and \(\softmax\). To avoid explicit computation of the scaling factor \(K\), \(\exp(x)\) is obtained from \(\tanh(x/2)\) through the ADD/SUB and LCU stages in Eq.~(\ref{eq:exp_tanh}). The \(\sigmoid(x)\) path further reuses \(\tanh(x/2)\) and only requires ADD/SUB logic and a final shifter, as shown in Eq.~(\ref{eq:sigmoid}). For \(\softmax\), we follow the Class-10 CNN Softmax-Hybrid design in~\cite{poco}: each \(e^{x_i}\) is generated by the \(\exp\) path, accumulated as the denominator, buffered in a FIFO, and normalized by the LCU.

\begin{figure*}[!t]
\centering
\includegraphics[width=\textwidth]{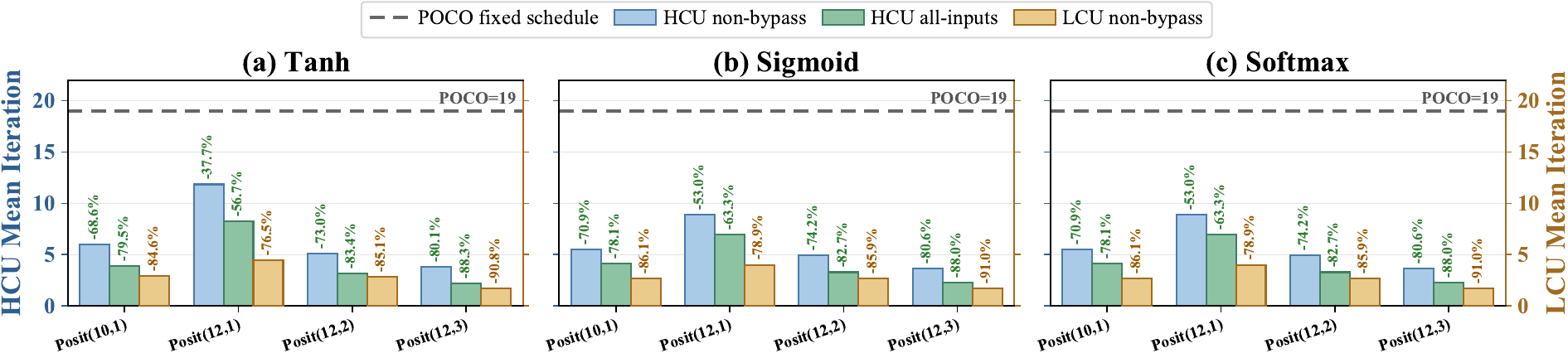}
\caption{Mean HCU/LCU iteration counts under fixed $g=2$ .Blue bars show HCU non-bypass inputs, green bars show HCU all-input averages,
and orange bars show LCU non-bypass inputs. The left and right y-axes correspond
to HCU and LCU iterations.}
\label{fig:iteration}
\end{figure*}

\begin{figure*}[!t]
\centering
\includegraphics[width=\textwidth]{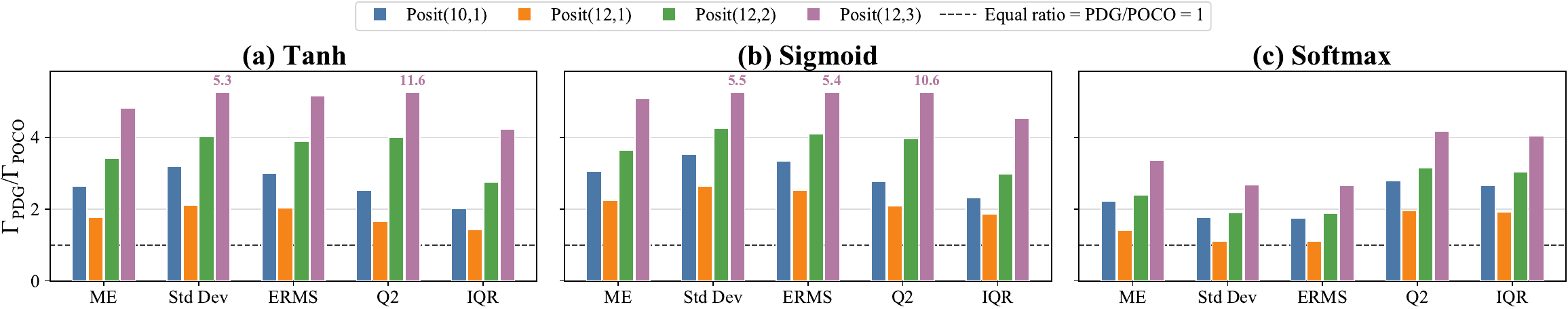}
\caption{Accuracy-per-iteration ratio of PDG over POCO~\cite{poco} for
(a) \(\tanh\), (b) sigmoid, and (c) softmax under five error metrics:
mean error (ME), standard deviation (Std Dev), root-mean-square error
(ERMS), median error (Q2), and interquartile range (IQR).A ratio above 1 indicates higher effective precision per iteration, and a
larger value is better.}
\label{fig:error_metrics_poco_pdg}
\end{figure*}

\section{Experimental Evaluation}
\label{sec:experiments}

\begin{figure*}[t]
\centering
\includegraphics[width=\textwidth]{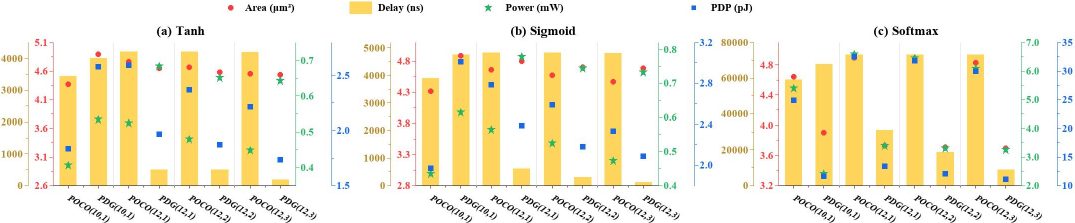}
\caption{PPA results of POCO~\cite{poco} and PDG under the 28-nm TSMC
library at 0.81 V, \(125^\circ\mathrm{C}\), and 200 MHz. For each Posit
format on the x-axis, POCO and PDG form a paired comparison group. Bars denote
delay, while blue square markers indicate the PDP reduction of PDG over POCO.}
\label{fig:activation_functions_combined}
\end{figure*}


Activation traces are collected from HuggingFace Transformer models, including BERT/ALBERT, ELECTRA, GPT-2, T5, and LLaMA-family models. We evaluate Posit(10,1), Posit(12,1), Posit(12,2), and Posit(12,3), using POCO as the baseline.The physical synthesis setup is summarized in Fig.~\ref{fig:activation_functions_combined}.

\subsection{Iteration Count\& Accuracy Analysis}
Fig.~\ref{fig:iteration} compares PDG mean iteration counts with the
POCO~\cite{poco} baseline under the fixed \(g=2\) setting. PDG reduces HCU
iterations by \(37.7\%\)--\(80.6\%\) on non-bypass inputs and by
\(56.7\%\)--\(88.3\%\) over all inputs; the LCU achieves
\(76.5\%\)--\(91.0\%\) reduction. Table~\ref{tab:redundant_iterations}
further shows that PDG reduces mean direction-reversal counts by
\(75.9\%\)--\(91.9\%\) in HCU and \(78.1\%\)--\(91.2\%\) in LCU on
non-bypass inputs, indicating more consistent rotation directions and fewer
redundant corrective iterations.

As shown in Fig.~\ref{fig:error_metrics_poco_pdg}, POCO achieves lower
absolute error by enforcing a fixed iteration schedule. However, this schedule
introduces redundant computation, whereas PDG removes redundant iterations by
exploiting Posit decode-guided scheduling. To evaluate the accuracy--iteration
tradeoff across different error statistics, we use the accuracy-per-iteration
ratio \(R_{\Gamma}(m)=\Gamma_{\mathrm{PDG}}(m)/\Gamma_{\mathrm{POCO}}(m)\),
where \(\Gamma(m)=-\log_{10}(E_m)/\bar{I}\). Here, \(E_m\) denotes the error
value under metric
\(m\in\{\mathrm{ME},\mathrm{Std~Dev},\mathrm{ERMS},\mathrm{Q2},\mathrm{IQR}\}\),
and \(\bar{I}\) is the mean HCU+LCU iteration count on non-bypass inputs.
A ratio above 1 indicates higher effective precision per iteration.

Fig.~\ref{fig:error_metrics_poco_pdg} shows that PDG improves
\(R_{\Gamma}\) across all five error metrics and all target formats.
The improvement ranges from \(1.43\times\) to \(11.65\times\) for
\(\tanh\), from \(1.86\times\) to \(10.57\times\) for sigmoid, and from
\(1.10\times\) to \(4.17\times\) for softmax. The smaller gain for softmax is
expected because its shared normalization denominator propagates local
approximation errors across the output.

\begin{table}[t]
\centering
\tiny
\caption{Mean direction reversals on non-bypass inputs.}
\label{tab:redundant_iterations}
\setlength{\tabcolsep}{1.2pt}
\renewcommand{\arraystretch}{0.78}
\resizebox{0.6\columnwidth}{!}{%
\begin{tabular}{@{}lrrrrrr@{}}
\toprule
Format & \multicolumn{3}{c}{HCU} & \multicolumn{3}{c}{LCU} \\
\cmidrule(lr){2-4}\cmidrule(lr){5-7}
 & POCO & PDG & Red. & POCO & PDG & Red. \\
\midrule
\posit{10}{1} & 10.56 & 2.02 & 80.8\% & 11.74 & 1.85 & 84.2\% \\
\posit{12}{1} & 10.67 & 2.57 & 75.9\% & 11.77 & 2.58 & 78.1\% \\
\posit{12}{2} & 11.10 & 1.71 & 84.6\% & 10.84 & 1.63 & 85.0\% \\
\posit{12}{3} & 11.70 & 0.94 & 91.9\% & 9.56 & 0.84 & 91.2\% \\
\bottomrule
\end{tabular}%
}
\end{table}

\subsection{PPA Analysis}

Physical synthesis results in Fig.~\ref{fig:activation_functions_combined} show that PDG mainly improves timing and energy
efficiency. We report the power-delay product,
\(\mathrm{PDP}=P\times D\), as an energy-per-operation proxy, where lower PDP
indicates better energy efficiency. For 12-bit formats, PDG reduces the
critical-path delay by \(41.7\%\)--\(45.2\%\) for \(\tanh\),
\(37.8\%\)--\(42.1\%\) for sigmoid, and \(20.2\%\)--\(30.9\%\) for softmax.
The corresponding PDP is reduced by \(21.0\%\)--\(24.1\%\),
\(10.5\%\)--\(15.7\%\), and \(58.7\%\)--\(63.1\%\), respectively. For single-input activations, the small \(10\)-bit datapath makes the
decode-guided control overhead more visible: PDG increases the area of
\(\tanh\) and sigmoid by \(29.5\%\) and \(37.7\%\), respectively. In sigmoid,
the area also slightly increases for 12-bit formats because the formulation in
\eqref{eq:sigmoid} introduces additional shift-and-add logic. In contrast,
softmax benefits more from PDG because its exponential and normalization
operations are repeated across multiple outputs. As a result, PDG reduces
softmax area by \(51.6\%\)--\(70.0\%\), power by \(46.5\%\)--\(55.1\%\), and
PDP by \(53.2\%\)--\(63.1\%\). Overall, PDG trades modest control overhead in
standalone activations for substantial delay and PDP reduction, while providing
large area--power--energy savings for the iteration-intensive softmax unit.


\section{Conclusion}

This paper proposes PDG-CORDIC, which uses decoded Posit fields to guide
iteration scheduling. Against the POCO baseline, PDG-CORDIC reduces the
iteration count and improves the accuracy-efficiency trade-off. Within a
28-nm TSMC physical synthesis, it shortens the critical path and
lowers the PDP of the activation function unit. These results support
PDG-CORDIC as a candidate for latency-sensitive edge-AI activation units.
Future work will integrate it into larger accelerator subsystems through
hardware-software co-design and evaluate it on real-time edge-AI workloads.


\bibliographystyle{ACM-Reference-Format}
\bibliography{ref}

\end{document}